\documentclass[journal]{IEEEtran}
\IEEEoverridecommandlockouts
\usepackage{upgreek,bm,cite,booktabs}
\usepackage{amsmath,amssymb,amsfonts}
\usepackage{graphicx}
\usepackage[normalem]{ulem}
\usepackage{subfigure,textcomp,xcolor}
\usepackage{threeparttable,ragged2e,makecell,multirow,tabularx}
\usepackage{dblfloatfix,cuted}
\usepackage{pifont,bbding}
\usepackage[pdftex]{hyperref}
\definecolor{blue}{rgb}{0.38,0.51,0.71}
\definecolor{red}{RGB}{175,49,39}
\hypersetup{colorlinks,linkcolor=red,citecolor=blue,
  pdftitle={Demonstration of Simultaneous Communication and Photonic Computing over Multicore Fiber Links},
  pdfauthor={Lu Zhang, Tianqi Cheng, Lin Ma, Lin Sun, Lin Jiang, Lianshan Yan, Zhipeng Bai, Weidong Shao, Zhiyong Zhao, Ming Tang, Zuyuan He, Bin Chen, Rendong Xu, Dianyuan Fan, Gangxiang Shen}}

\begin{document}

\newcommand{\JLTstatus}{Author's manuscript accepted for publication in the Journal of Lightwave Technology.}
\newcommand{\JLTnotice}{\textcopyright{} 2026 IEEE. Personal use of this material is permitted. Permission from IEEE must be obtained for all other uses, in any current or future media, including reprinting/republishing this material for advertising or promotional purposes, creating new collective works, for resale or redistribution to servers or lists, or reuse of any copyrighted component of this work in other works.}
\ifdefined\iflatexml
  \newcommand{\JLTtitlecredit}{\thanks{\textit{\JLTstatus}\space\JLTnotice}}
\else
  \newcommand{\JLTtitlecredit}{}
\AddToHookNext{shipout/foreground}{%
  \put(0,-31){\makebox[\paperwidth][c]{\footnotesize\itshape
    \JLTstatus}}%
  \put(0,-762){\makebox[\paperwidth][c]{\parbox[t]{\textwidth}{%
    \normalfont\fontsize{7.7}{8.8}\selectfont
    \centering \JLTnotice\par}}}%
}
\fi

\title{Demonstration of Simultaneous Communication and Photonic Computing over Multicore Fiber Links}

\author{Lu Zhang, Tianqi Cheng, Lin Ma, Lin Sun, Lin Jiang, Lianshan Yan, Zhipeng Bai, Weidong Shao, Zhiyong Zhao, Ming Tang, Zuyuan He, Bin Chen, Rendong Xu, Dianyuan Fan, Gangxiang Shen

\JLTtitlecredit
\thanks{This work is supported by the National Natural Science Foundation of China (62475178, 62431024), Central Guidance Funds for Yangtze River Delta Sci-Tech Innovation Community of China (2024CSJGG2600) and Key Project of the Jiangsu Provincial Basic Research Program (BK20253041).}

\thanks{L.\nobreakspace{}Zhang, L.\nobreakspace{}Sun, Z.\nobreakspace{}Bai, W.\nobreakspace{}Shao and G.\nobreakspace{}Shen are with School of Electronic and Information Engineering, Soochow University, Suzhou, 215006, China. T.\nobreakspace{}Cheng, L.\nobreakspace{}Ma and Z.\nobreakspace{}He are with State key laboratory of photonics and communications, Shanghai Jiao Tong University, Shanghai, 200240, China. L.\nobreakspace{}Jiang and L.\nobreakspace{}Yan are with School of Information Science and Technology, Southwest Jiaotong University, Chengdu, 611756, China. M.\nobreakspace{}Tang and Z.\nobreakspace{}Zhao are with Wuhan National Lab for Optoelectronics (WNLO), School of Optical and Electronic Information, Huazhong University of Science and Technology, Wuhan, 430074, China. B.\nobreakspace{}Chen is with School of Computer Science and Information Engineering, Hefei University of Technology, Hefei, 230009, China. R.\nobreakspace{}Xu and D.\nobreakspace{}Fan are with Jiangsu Key Laboratory for Subsea Communications and Sensing, Changshu, 215500, China.
}

\thanks{We would like to thank Mr. Qingyu He and Mr. Xianyun Zhang for their help during the revision of this paper.}

\thanks{\textit{Corresponding author: Lin Sun, (E-mails:\nobreakspace{}linsun@suda.edu.cn)}}
}
\maketitle
\begin{abstract}

High-capacity fiber-optic communication links could also provide a physical platform for sensing and the subsequent signal processing like subsea monitoring.
However, conventional architectures typically transmit data to receivers at remote locations for subsequent processing, which increases processing latency and requires additional transmission resources.
To address these challenges, we propose and experimentally demonstrate the simultaneous communication and photonic computing over multicore-fiber (MCF) links.
The dispersion and spatial coupling characteristics of the MCF are exploited as computational resources for feature extraction.
Using the MNIST dataset as a benchmark, photonic computing is experimentally demonstrated over a single-wavelength 60-km 320-Gbps communication link.
An enhancement of over 9.20\% in classification accuracy is achieved through the design and fabrication of special MCFs with an elevated spatial mode dispersion (SMD) of up to 69.88 ps/km.
These results demonstrate the feasibility of integrating optical communication and photonic computing in a common MCF link, providing a potential basis for low-latency optical signal-processing and future distributed-sensing applications.

\end{abstract}


\section{Introduction}

Besides communication data transmission, the conventional fiber-optic communication links could also provide a platform for other applications like optical sensing and distributed signal processing.
Studies on the integration of sensing or computing functionalities over fiber-optic communication links have been conducted, including distributed acoustic sensing (DAS)\cite{he2023integrated}, forward sensing via analyzing optical polarization state \cite{zhan2021optical} and distributed sensing joints at the in-line repeaters \cite{cai2025advanced}.
More practically, the Scientific Monitoring and Reliable Telecommunications (SMART) protocol standardizes the application use of submarine telecommunication cables as the undersea distributed observatories with multiple-parameter sensing capability \cite{qiu2019underwater}.
However, under the current SMART configuration, the sensing information which is captured by distributed sensing joints, also needs to be propagated over the long-reach fiber link, then processed by electronic digital signal processors (DSPs) at shores for extracting the useful features to be monitored.
Such resulting transmission and processing latency contradicts the requirement of real-time monitoring functionality for the SMART network.
So, if optical signal processing could be seamlessly implemented over the communication fiber link, the processing latency for those data generated at the distributed locations would be significantly reduced.

As emerging applications impose increasingly stringent requirements on energy efficiency and computational latency, conventional electronic computing architectures face fundamental bottlenecks.
Thus, photonic computing has emerged as a transformative paradigm to overcome the limitations of electronic processors, leveraging photons for high-speed, energy-efficient data processing.
For example, the optical free-space architectures such as diffractive deep neural networks (D2NN), demonstrated all-optical inference using 3D-printed diffractive layers, suitable for applications in all-optical image analysis, feature detection, and object classification \cite{lin2018all,wetzstein2020inference}.
However, the large physical size and limited reconfigurability of the D2NN approach make it unsuitable for direct integration into chips or edge computing implementation in SMART networks.
At the same time, advancements have centered on photonic integrated circuits (PICs), which use nanophotonic components like Mach–Zehnder interferometers and microring resonators to perform matrix operations at the speed of light \cite{shen2017deep,wetzstein2020inference}.
To improve the scalability of such architectures, automated calibration techniques for large-scale interferometer arrays have also been developed to accurately control amplitude and phase in photonic processors \cite{di2026high}.
In addition, various multiplexing schemes including time-division multiplexing (TDM), wavelength-division multiplexing (WDM) and space-division multiplexing (SDM) have been employed to enhance the parallelism and data throughput of such photonic computing systems \cite{ou2025hypermultiplexed,li2025minimalist}.

On the other hand, alternative photonic computing paradigms based on diffractive and structured light have been explored to directly perform convolution operations and feature extraction \cite{huang2025diffraction,guo2025optical}.
Furthermore, a fiber propagation based computing architecture has been proposed that leverages temporal encoding and distributed feedback to perform multiple convolution operations on input data within a single layer \cite{redding2024fiber}.
Moreover, via utilizing the nonlinear and dispersive characters of optical field propagation, the feedforward fiber transmission could be directly employed as the nonlinear and expanded kernels in optical neural networks \cite{fischer2023neuromorphic}.
In addition to nonlinear propagation over SMFs, multi-mode diffractive propagation could also be harnessed to perform neural network computing \cite{teugin2021scalable, rahmani2018multimode}.%

In this work, we proposed, for the first time, an integration of photonic computing and communication over multicore fiber (MCF) links.
To achieve enhancement in the computing accuracy of a neural network with expanded nodes, we pursued a high-level time stretching by specially designing and fabricating the elevated spatial mode dispersion of 4-core MCFs with the standard cladding diameter.
As a proof-of-concept demonstration, integration of photonic computing over space division multiplexing (SDM) communication system is validated using the fabricated 35-$\mu$m core pitch 4-core MCFs, which successfully supports the high-performance extreme learning machine (ELM) computing with enhanced classification accuracy and 320-Gbps reliable quadrature phase shift keying (QPSK) transmissions.
94.2\% accuracy in test classification is achieved on the MNIST dataset to emulate the information to be processed at the distributed locations within fiber links, outperforming 85\% accuracy in optical back-to-back (BtB) case.
Finally, a new vision for edge computing based on the proposed simultaneous computing and communication over SMART networks is innovatively introduced.

\section{Numerical simulations on photonic computing via MCFs}

Coupled-core MCFs (CC-MCFs) represent one possible candidate for future subsea SDM communication.
Meanwhile, weakly coupled MCFs, hollow-core fibers, and other fiber architectures may also be considered, depending on the required trade-offs among spatial coupling, transmission performance, transceiver complexity, cost, and power consumption.
In this work, CC-MCFs are investigated as an exploratory platform for evaluating the benefits of enhanced spatial mixing and SMD in photonic computing.

To validate the photonic computing functionality over MCFs, we first developed a numerical model of photonic extreme learning machine (ELM) via optical SDM propagation, with schematic depicted in Fig. \ref{fig:sim_ICAC}(a).
Here, we choose the 2-dimensional (2D) information of the MNIST handwritten-digit dataset to emulate the information to be processed.
As depicted in Fig. \ref{fig:sim_ICAC}(a), the original 28×28-pixel images were down-sampled to 15×15 pixels using bilinear interpolation, followed by grayscale quantization into 12 discrete levels.
Details on obtaining the optimal parameters during the down-sampled processing can be referred to \emph{Appendix}.
The processed images were then serialized in raster-scanning order, and the pixel values were encoded into the amplitude of a continuous waveform.
For the $m^{\mathrm{th}}$ image, the serialized pixel sequence can be denoted as $\mathbf{S}_m=[S_m(1),S_m(2),\ldots,S_m(N)]$, where $N$ is the pixel count of a $\sqrt{N}\times\sqrt{N}$ size handwritten digit picture.
The corresponding complex-valued encoded waveform is generated, where $\hat{\mathbf{S}}_m= Hilbert\{\mathbf{S}_m\}$ represents the Hilbert transform of $\mathbf{S}_m$:
\begin{equation}
\mathbf{E}_m=\mathbf{S}_m+j\hat{\mathbf{S}}_m.
\end{equation}
A guard interval consisting of $N_g$ zeros is inserted between consecutive images.
The input waveform to digital-to-analogue converter (DAC) is constructed by sequentially concatenating the encoded signals for all images:

\begin{equation}
\mathbf{E}=\{\mathbf{E}_1,\underbrace{0\,0\,\cdots\,0}_{N_g},\mathbf{E}_2, \underbrace{0\,0\,\cdots\,0}_{N_g}, \cdots\, \mathbf{E}_M, \underbrace{0\,0\,\cdots\,0}_{N_g}\},
\end{equation}
where $M$ denotes the total number of images.

After the complex time-encoded signal is injected into one MCF core, the adjacent cores could generate delayed replicas of the signal due to IC-XT \cite{sun2023theoretical} which could expand the hidden layer nodes count in ELMs, as illustrated in the inset of Fig. \ref{fig:sim_ICAC}(a).
Moreover, the stochastic nature of IC-XT in MCFs naturally fulfills the requirement of random weights between the input and hidden layers in photonic ELM computing.
Simultaneously, SMD in MCFs causes the time-domain pulse broadening as different spatial modes propagate with distinct group delays, which has also been shown in Fig. \ref{fig:sim_ICAC}(a).
With the assistance of temporal encoding for the information to be processed, such time-domain stretching could indicate the increasing of hidden-layer node count in ELMs.
Consequently, the joint impact of random IC-XT and SMD in MCFs facilitates the high-precision prediction of ELM by providing higher dimensional features beyond simple pixel intensities.

\begin{figure*}[!t]
	\vspace{-0.5em}
      \centering
     \includegraphics[width=516.00610pt,height=220.25230pt]{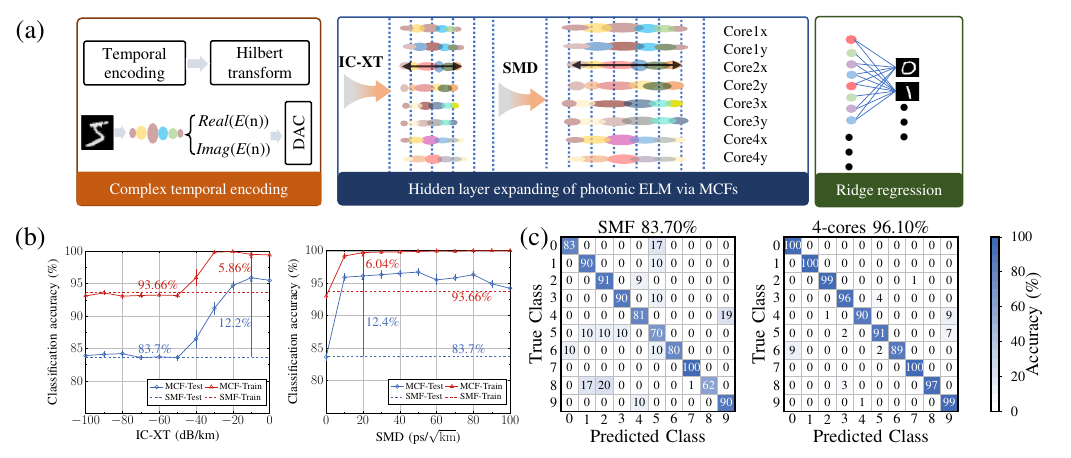}
   \caption{Numerical simulations on photonic computing via the dispersion and IC-XT managed MCFs. (a) Illustration of the hidden-layer expansion phenomenon by utilizing the characters of SMD and IC-XT in MCFs. (b) IC-XT and SMD impact on classification accuracy. (c) Confusion matrix of SMF- and MCFs-based photonic computing.}
\label{fig:sim_ICAC}
\end{figure*}

Temporally encoded information propagation in MCFs could be numerically described by the coupled nonlinear Schrödinger equations (CSNEs) which can be solved by the split-step Fourier (SSF) method, with details provided in \emph{Appendix}.
For example, for 4-core MCFs propagation, the output signals from four cores with two polarization components could be obtained at the end of MCFs.
The received sequences were respectively normalized and downsampled to 1 sample per symbol.
The magnitude information of the received signals was extracted and used as the feature values for classification.
The strong mode coupling in the MCF introduces spatial mixing among different cores and polarization modes.
Therefore, parallel feature values were concatenated to maintain the correspondence between input pixel and its high-dimensional mapped representation, where the mapped feature vector corresponding to the $n^{\mathrm{th}}$ pixel can be defined as
\begin{equation}
\mathbf{t}^{(m)}(n)=
[|E_{1,x}^{(m)}(n)|,|E_{1,y}^{(m)}(n)|,\ldots,
 |E_{4,y}^{(m)}(n)|].
\end{equation}
Here, the subscript numeral of \(E\) identifies the corresponding MCF core, while \(x\) and \(y\) denote the two polarization components.
For each image, feature extraction covered both the $N$-symbol image interval and the subsequent $N_g$-zeros guard interval to retain delayed signal components extending into this interval. Accordingly, the feature vector for the $m^{\mathrm{th}}$ image can be expressed as

\begin{equation}
\begin{aligned}
\mathbf{h}_m =[\mathbf{t}^{(m)}(1),\mathbf{t}^{(m)}(2),\ldots,\mathbf{t}^{(m)}(N+N_g)]
\in\mathbb{R}^{8(N+N_g)}.
\end{aligned}
\end{equation}

By stacking the feature vectors of all $M$ images, the hidden-layer feature matrix of the ELM is obtained as
\begin{equation}
H=
\begin{bmatrix}
\mathbf{h}_1\\
\mathbf{h}_2\\
\vdots\\
\mathbf{h}_M
\end{bmatrix}
\in\mathbb{R}^{M\times8(N+N_g)}.
\end{equation}
The number of columns in matrix $H$ represents the feature dimension obtained through MCF propagation.
It can be known that the feature dimension increases by a factor of 4 compared with SMFs.
Then, output-weight matrix $\bm{B}$ can then be derived by:
\begin{align}
\bm{B} = ( \mathbf{H}^\top \mathbf{H} + \frac{\mathbf{I}}{C} )^{-1}
\mathbf{H}^\top \mathbf{Y},
\label{eq:B}
\end{align}
\textcolor{red}{$\mathbf{Y}$ }denotes training labels with length $M$, which is encoded into the one-hot format.
To pursue a stable calculation of $\bm{B}$, Leave-One-Out (LOO) cross-validation is applied to get reliable results by optimizing the regularization parameter ${C}$ (\emph{Appendix}) \cite{shao2015effective}.
The classification results of testing blocks $\mathbf H_{test}$ can be obtained through a linear transformation from the hidden layer to the output layer by ${\mathbf{\hat Y}}_{test} =  \mathbf H_{test} \cdot \bm{B}$.

To investigate the joint impact of SMD and IC-XT on the ELM classification performance, we choose the MNIST dataset as the benchmark with the numbers of training and testing samples set at 600 and 100 respectively.
During the simulation, the transmitted sequence was at the oversampling factor of 2 with system sampling rate at 80-GSa/s, corresponding to a 40-Gbaud modulation rate before being launched into MCF.
A zero-valued guard interval of $N_g=20$ symbol periods was inserted after each image. Since one symbol period is $T_s=25~\mathrm{ps}$,
the guard interval corresponds to $T_g=N_gT_s=500~\mathrm{ps}$.
Fig. \ref{fig:sim_ICAC}(b) illustrates the impact of IC-XT and SMD in 50-km MCFs on the classification accuracy at the launched optical power of 0 dBm, with the SMFs (50 km) based ELMs as the baseline.
Results demonstrate that increases in both the IC-XT and SMD levels of MCFs is beneficial to the improvement of classification accuracy of photonic ELMs.
With SMD value fixed at 20 $ps/\sqrt{km}$, taking advantage of the increased IC-XT level up to -10 dB/km, the classification accuracy of the test dataset by using 4-core MCFs outperforms SMFs by 12.2\%.
As for the SMD impact, with the IC-XT level fixed at -10 dB/km, the classification accuracy of MCFs-based ELM could also achieve 12.4\% gain over SMFs.
Consequently, after optimizing IC-XT and SMD of 4-core MCFs, the overall classification accuracy for SMFs- and 4C-MCFs-based ELMs is 83.7\% and 96.1\% respectively, with corresponding confusion matrix shown in Fig. \ref{fig:sim_ICAC}(c).

\section{Experimental demonstration of photonic computing over MCFs}

We first designed and fabricated 4-core MCFs with the target of achieving high-level IC-XT and SMD, for experimentally demonstrating the seamless integration of photonic computing and MCF communications.
For the purpose of achieving high-capacity MCF transmission, we aim to fabricate randomly-coupled MCFs whose SMD can be below 10 $ps/\sqrt{km}$ and thus potentially support the long-haul submarine transmissions \cite{Hayashi2016}.
While for considering the computing performance, we have to find a compromise between the hidden node expansion via elevating the link SMD and the transmission performance.
Consequently, we design the cores of 4-core fiber to be homogeneous cores, all featuring a step-index structure with a fixed core diameter of 9 $\mu$ m and a relative refractive index difference of $\Delta$ = 0.35\% between the core  and cladding.
Considering the fabrication-induced errors, we set a 1\% difference in the diameters of two of the cores.
Fiber design is numerically validated at a wavelength of 1550 nm.
Fiber radius and twist rate are assumed at 0.08 m and a few $\pi$ rad/m respectively.
Based on the MCFs design theory (provided in \emph{Appendix}), the simulated SMD (per km) as a function of core pitch is shown in Fig. \ref{ctq1}(a).
To account for the variations in core size during fabrication, a 1\% difference in core diameter between adjacent cores was included in the simulations. This dimensional mismatch leads to different propagation constants and group delays, yielding a differential group delay of approximately 80 ps/km in the uncoupled limit.
The results indicate that, at the propagation distance of 1 km, the SMD reaches a minimum of approximately 2.3 ps at a core pitch of around 20 $\mu$m.
Beyond this point, SMD increases with a larger core pitch and eventually saturates at around 80 ps when core pitch is greater than 30 $\mu$m. This is attributed to the fact that, under the weak core coupling condition, the group delay of the eigenmodes transforms into the inter-core group velocity difference, which is  introduced by the initially set inter-core dimensional discrepancy.
Moreover, we theoretically estimated the IC-XT at a 1 km fiber length for core pitches ranging from 30 to 40 $\mu$m.
As illustrated in Fig. \ref{ctq1}(b), when the core pitch $\Lambda$ approaches 30 $\mu$m, complete coupling between the two cores would happen.
As the core pitch $\Lambda$ increases linearly, the magnitude of IC-XT decays exponentially.
Considering the potential fabrication error, we aim to investigate the special case of $\Lambda$ = 35 $\mu$m, with a balanced performance of SMD and IC-XT.

\begin{figure}[!t]
\centering
\includegraphics[width=232.22159pt,height=160.35231pt]{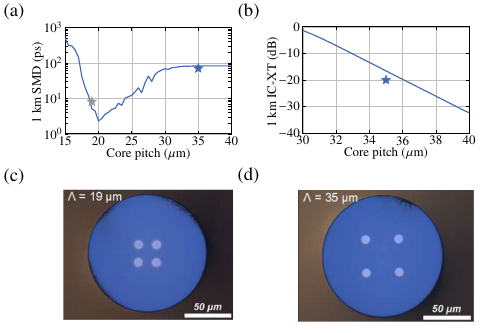}
\caption{{Design and fabrication of SMD and IC-XT managed 4-core MCFs.} ({a}) Predicted SMD and ({b}) IC-XT versus core pitch. Cross-sectional views of 4-core MCFs with core pitch at ({c}) 19 $\mu$m and ({d}) 35 $\mu$m. }
\label{ctq1}
\end{figure}

Based on the theoretical estimation results, we fabricated the 4-core MCFs with core pitch $\Lambda$ at 35 $\mu$m along with the comparative 19-$\mu$m core pitch of MCFs, with corresponding cross-sectional views given in Fig. \ref{ctq1}(c) and (d).
Both fabricated MCFs are within the standard cladding diameter of 125 $\mu$m.
Fiber length is about 50 km for $\Lambda$ = 19 $\mu$m and 10 km for $\Lambda$ = 35 $\mu$m, with corresponding attenuation measured at 0.28 dB/km and 0.21 dB/km respectively.
With the assistance of the fan-in/fan-out (FIFO) couplers, we measured the crosstalk matrix of two fibers as shown in Fig. \ref{ctq2}(a) and (b) for different core pitch cases.
Crosstalk matrix of $\Lambda$ = 19 $\mu$m exhibits a random inter-core coupling, while for the matrix of $\Lambda$ = 35 $\mu$m the crosstalk between diagonally-positioned cores is lower, with measured IC-XT values slightly higher than the simulated results.
Then, we measured SMD values of two types of fibers using the swept wavelength method \cite{Sakamoto-16}.
Fig. \ref{ctq2}(c) and (d) depict the inverse Fourier transform of optical power values at different wavelengths transmitted through these two types of MCFs, which represents the relationship between group delay and its distribution probability.
It indicates that the standard deviation of 50-km fiber length for $\Lambda$ = 19 $\mu$m is about 57.04 ps and 698.75 ps of 10 km fiber length for $\Lambda$ = 35 $\mu$m.
Given that for $\Lambda$ = 19 $\mu$m, strong mode coupling exists between eigenmodes, resulting in SMD growing with the square root of fiber length, then SMD could be derived at 8.07 ps/$\sqrt{\mathrm{km}}$.
In contrast, for $\Lambda$ = 35 $\mu$m, the eigenmodes are weakly coupled, leading to a linear increase in SMD with fiber length, thus the SMD is about 69.88 ps/km.
The measured values of IC-XT and SMD are annotated with stars in different colors in Fig. \ref{ctq1}(a) and (b), demonstrating good agreement with the simulated results.

\begin{figure}[!t]
\centering
\includegraphics[width=256.29611pt,height=191.27011pt]{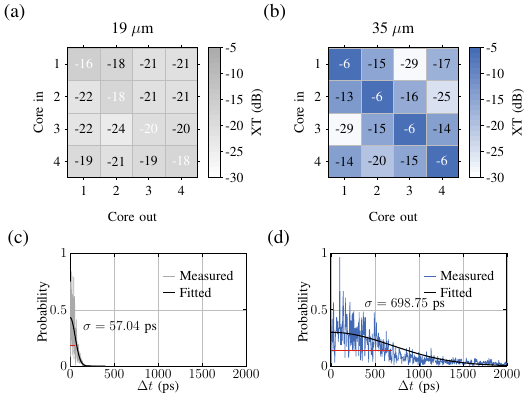}
\caption{Measured IC-XT matrix of fabricated 4-core MCFs with core pitch at (a) 19 $\mu$m and (b) 35 $\mu$m. Measured SMD of fabricated 4-core MCFs with core pitch at (c) 19 $\mu$m and (d) 35 $\mu$m.}
\label{ctq2}
\end{figure}

Using the fabricated MCFs with elevated IC-XT and SMD, we conducted comparative experiments to evaluate the photonic computing performance over the optical SDM communication links, with schematic diagram illustrated in Fig. \ref{fig:EX_setup}.
\begin{figure*}
	\vspace{-0.9em}
	\centering
	\includegraphics[width=516.00243pt,height=183.10153pt]{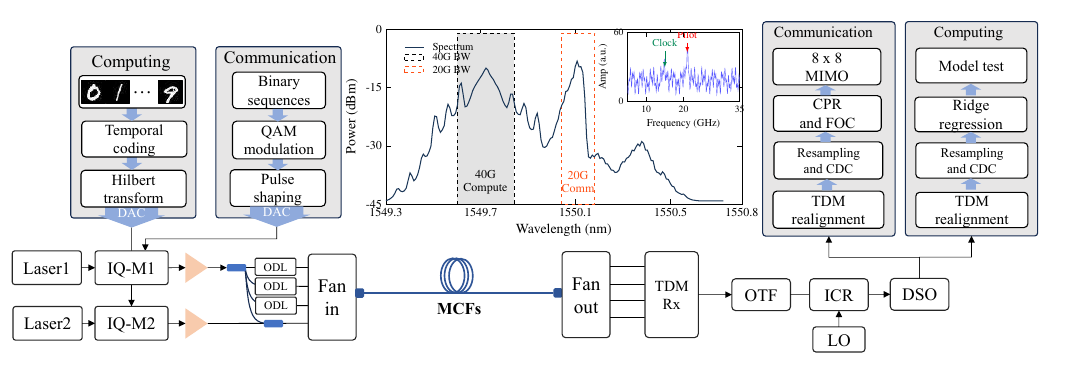}
	\vspace{-1.4em}
	\caption{Experimental setup for demonstrating the photonic computing implemented on the optical MCFs communication link.}
	\label{fig:EX_setup}
\end{figure*}
For the multiplexing of optical communication signals and the emulated information to be processed at distinct wavelengths, two separated optical IQ modulation procedures are performed at different rates and then coupled by an optical coupler.
The DP-QPSK communication signal and the photonic computing signal were transmitted at center wavelengths of 1550.12 nm and 1549.72 nm, respectively.
The optical DP-QPSK communication signal was generated at a symbol rate of 20 Gbaud using digital pulse shaping.
A pilot tone with a frequency offset of 21 GHz from the carrier was simultaneously transmitted with the DP-QPSK communication signal for frequency offset compensation during the receiving-side DSP.
For the pre-DSP processing of photonic computing, each MNIST image was first resized to 15×15 pixels and quantized into 12 discrete grayscale levels.
The processed image was then serialized in raster-scan order to form a temporal sequence of (N=225) samples. The quantized pixel values were mapped to the amplitude levels of a real-valued temporal waveform. To generate a complex-valued computing signal, the analytic signal was constructed using a Hilbert-transform-based operation, and the real and imaginary components were applied to the in-phase and quadrature channels of the DAC, respectively.
The 500-ps guard interval is used to mitigate SMD-induced temporal overlap between consecutive images in the cascaded 60-km link. Although the 10-km MCF with a core pitch of 35 $\mu$m alone exhibits an SMD of 698.75 ps, the subsequent 50-km MCF with a core pitch of 19 $\mu$m provides strong random inter-core coupling, which reduces the effective inter-core walk-off through averaging of the optical fields among the cores (as shown in Fig.9 in Appendix).
Then, the analogue computing waveform was generated at 40 Gbaud using rectangular pulse shaping. An oversampling factor of 3 samples per symbol was employed, corresponding to an AWG sampling rate of 120 GSa/s. The computing signal was independently generated from the 20-Gbaud communication signal.
Thus, its 40-Gbaud symbol rate is determined by the temporal-encoding scheme and does not represent the transmission rate of the communication channel.
DC removal was performed within the DAC to obtain zero-mean electrical drive signals for IQ modulation.
The RF signals applied to the IQ transmitter ranged from -250 mV to +250 mV.
The finite memory depth of the DAC (524,288 samples) limits the number of images that can be included in a single continuously generated waveform. In the present experiment, this limitation resulted in 600 training images and 100 test images. Nevertheless, the DAC memory limitation is a major concern only during waveform generation and training-data acquisition. After the ELM output-weight matrix has been trained, additional unseen patterns can in principle be evaluated by sequentially reloading the DAC, without retraining the readout layer. This procedure is valid provided that the MCF-based optical feature mapping remains sufficiently stable.
\begin{figure*}[!b]
\includegraphics[width=528.91707pt,height=189.44536pt]{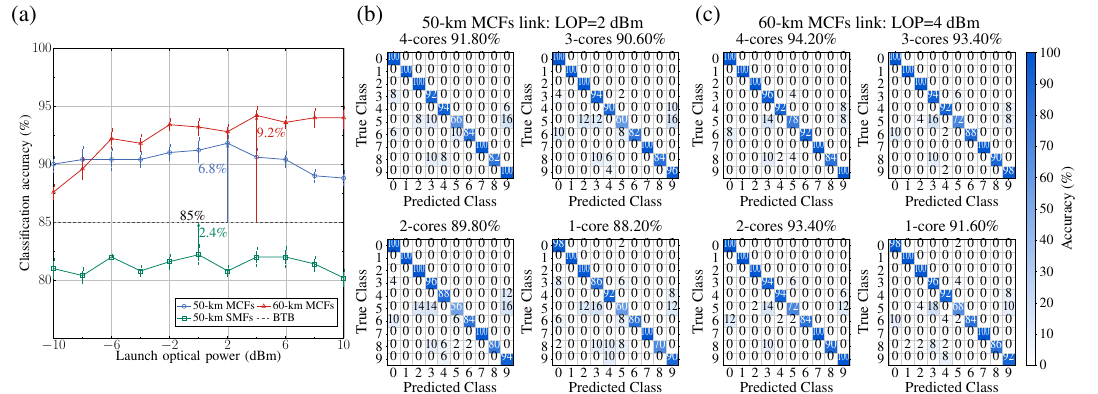}
\caption{Experimental results of computing performance characterization: (a) Test accuracy of photonic computing under different LOP values. Confusion matrix of photonic computing implemented over (b) 50-km link by using only the 19-$\mu$m core pitch MCF and (c) 60-km heterogeneous link by using 35-$\mu$m and 19-$\mu$m core pitch MCFs. }
\label{fig:macx}
\end{figure*}

As for the propagated fiber link, we investigated two cases of MCFs propagation: 1) 50-km link by MCFs with $\Lambda$ = 19 $\mu$m. 2) 60-km link constructed by two different types of MCFs.
The 60-km heterogeneous link consisted of a 10-km moderately coupled MCF with a core pitch of  $\Lambda$ = 35 $\mu$m, followed by a 50-km strongly coupled MCF with a core pitch of  $\Lambda$ = 19 $\mu$m.
This order was selected to first exploit the relatively large SMD of the moderately coupled section and then use the strong coupling of the second section to further mix the spatial modes and balance the optical power among the four cores.
Although the 10-km MCF with a 35-$\mu$m core pitch exhibits enhanced SMD characteristics but a moderate level of mode coupling, its use as an isolated link provides limited feature diversity because of the relatively weak accumulated inter-core coupling over the short propagation distance. Therefore, it was used as an additional coupling section along with the 50-km strongly coupled MCF to further enrich the optical feature space.
Future work will investigate the optimization of MCF-based optical feature mapping through fiber-design and link-configuration engineering, including the arrangement and concatenation order of heterogeneous MCF sections.
The quantitative influence of MCF nonlinearities on the optical feature mapping and neural-network computing performance will also be studied.
Before injecting the optical multiplexed signals into the MCF, the communication branch was amplified by an EDFA and divided into four tributaries with different delay lines for SDM transmission.
In contrast, the computation signal was independently generated and wavelength multiplexed with the communication signal, then launched only into one core of the MCF.

Communication and computational information are co-propagated along these two cases of MCF links.
At the receiver, a time-domain multiplexing (TDM) receiver is employed after the fan-out coupler.
Following the scheme proposed in \cite{van2014time}, signals from different cores are sequentially routed through optical delay paths and switches, resulting in time-shifted signals at the coherent receiver.
The LO was directly connected to the coherent receiver without undergoing the splitting, delaying, and gating operations applied to the received signals. Consequently, after temporal realignment, the signals from different cores could exhibit different LO phase-noise realizations. To accommodate this carrier-asynchronous reception, MIMO carrier phase recovery (MIMO–CPR) was incorporated into the MIMO equalization process to track the channel-dependent phase errors, following the approach described in \cite{shibahara2024recursive,shibahara2021mimo}.
Then, the co-propagated signals are filtered at different wavelengths by an optical tunable filter (OTF), followed by coherent detection with the similar local oscillator frequency.
After sampling and storage by a digital storage oscilloscope (DSO), distinct DSP procedures are then employed for both communication and computing information respectively.
For communication DSP, TDM realignment, resampling, chromatic dispersion compensation, carrier phase recovery, frequency offset compensation (FOC) and 8$\times$8 MIMO equalization are performed in line to recover the optical SDM signals.
Among them, FOC is performed based on the frequency offset estimation between the pilot tone with fixed frequency and LO frequency.
MIMO equalization in the 8$\times$8 form is first trained by LMS algorithm, then self-updated in blind mode.
At last, Q factor which could be derived from the bit error rate is used as the metric to evaluate the signaling performance of communication.
The 40-Gbaud computing waveform was acquired using an oscilloscope operating at 256 GSa/s, corresponding to 6.4 samples per symbol. The means of the acquired I and Q components were first subtracted separately. The resulting sequences were then resampled to 4 samples per symbol and processed by a Gardner timing-recovery module. After timing recovery, the signals were downsampled to one sample per symbol at the recovered symbol instants. The magnitude of each resulting complex sample was then extracted and supplied to the subsequent computing DSP. Thus, the 1-sps representation was obtained after timing recovery from an oversampled waveform, rather than through direct acquisition at the symbol rate.
Then, coarse synchronization is performed based on the padded zeros at the start of computing information.
After amplitude demodulation, the data are re-organized into the hidden matrix $\mathbf{H}_{M\times8(N+N_g)}$, $M$ represents the total number of images, $N$ denotes the pixel count per image and the factor of 8 is contributed by the enhanced spatial dimension of the employed 4-core MCFs.
During the training procedure, the labels are encoded in one-hot format to ensure mutual independence among different classes.
The training set consists of 600 images arranged in a random order and the test set contains 100 images in total with 10 images per class.
Output-weight matrix $\mathbf B$ is obtained based on Eq. \ref{eq:B} using the constructed hidden matrix $\mathbf{H}_{M\times8(N+N_g)}$ and corresponding labels.
Subsequently, the test samples are fed into the trained model to predict the class which corresponds to the maximum value in \textcolor{red}{$\mathbf {\hat Y}$}.

\begin{figure*}[!t]
\includegraphics[width=516.02844pt,height=147.72729pt]{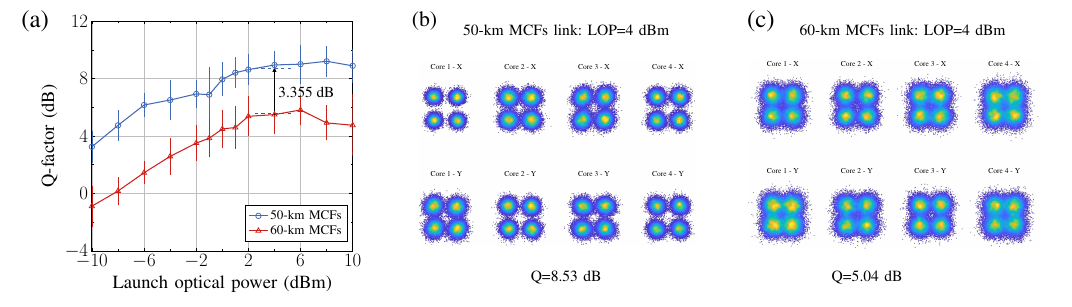}
\caption{Experimental results of communication performance characterization: (a) Q factors (mean values for 10 measurements) against LOP. Constellation diagrams of (b) 50-km link by using MCFs with 19-$\mu$m core pitch MCF only and (c) 60-km heterogeneous link by using 35-$\mu$m and 19-$\mu$m core pitch MCFs.}
\label{fig:Q_i}
\end{figure*}

Results of photonic computing implemented on the optical MCF communication link are depicted in Fig. \ref{fig:macx} and Fig. \ref{fig:Q_i}.
Figure \ref{fig:macx}(a) illustrates the variation in test accuracy of the trained ELM model as a function of increasing LOP into MCFs.
Using the optical BTB case as the baseline, two MCF links are investigated: 1) 50-km MCFs with core pitch $\Lambda$ = 19 $\mu$m; 2) 60-km heterogeneous link constructed by 10-km MCFs with $\Lambda$ = 35 $\mu$m and 50-km MCFs with $\Lambda$ = 19 $\mu$m.
As indicated by Fig. \ref{fig:macx}(a), the employment of MCFs introduces a significant improvement in test classification accuracy over the optical BTB case, with the maximum gain at 6.8\% and 9.2\% using the 50-km and 60-km MCFs links respectively.
The 50-km SMF exhibits a lower classification performance than the BTB case, with a test accuracy of 82.60\%, whereas the BTB accuracy is 85.0\%.
This result suggests that the performance improvement cannot be attributed simply to the increased propagation distance.
Although fiber propagation introduces additional transformations to the input waveform, the 50-km SMF does not provide sufficient spatial diversity to generate a more effective high-dimensional feature representation, resulting in a lower test accuracy than the BTB case.
In contrast, under the same 50-km propagation distance, the MCF provides additional spatial dimensions through multiple cores, leading to a richer hidden-layer representation and consequently improved classification performance.
The confusion matrices of two different propagation cases are depicted in Fig. \ref{fig:macx}(b) and (c).
To evaluate the influence of the number of utilized cores on the computing performance, the MCF cores were gradually selected following a fixed order (1x, 1y, 2x, ..., 4x). The results correspond to these fixed core configurations rather than averaged or optimized combinations. This fixed selection strategy ensures a consistent comparison, since different cores may exhibit different coupling characteristics due to their physical structures and fabrication variations.
As a general trend in Fig. \ref{fig:macx}(b), test-dataset accuracy improves as the number of receiving cores increases up to 4.
Quantitative evaluation on the impact of receiving cores number on classification accuracy is given in \emph{Appendix}.
In addition, the computing performance of 60-km heterogeneous MCF link is better than 50-km MCFs with a fixed core pitch at $\Lambda$ = 19 $\mu$m, which is due to the enlarged SMD with the specific MCF design.
Consequently, the gain in classification accuracy could be attributed to two reasons: 1) The elevated spatial multiplicity of MCFs leads to the expanded hidden nodes in photonic ELMs. 2) The specific design of improved SMD leads to further spreading in hidden nodes.
The temporal stability of the MCF-based optical feature mapping was evaluated under fixed experimental conditions. The MCF link, optical alignment, optical power, laser operating conditions, receiver configuration, and signal-processing settings were kept unchanged, and 10 independent measurements were performed over an approximately 2-hour period. For each measurement, the ELM output-weight matrix $\bm{B}$ was independently obtained to assess the repeatability of the optical feature mapping and the resulting readout.
The Frobenius norm of $\bm{B}$ was 1.7030$\ensuremath{\pm}$0.0057 (mean$\ensuremath{\pm}$standard deviation), corresponding to a coefficient of variation of 0.335 \%. The small variation in the overall readout scale indicates that the MCF-based feature mapping remained sufficiently repeatable throughout the measurement period. These results demonstrate an experimentally verified system-stability timescale of at least approximately 2 hours under the stated laboratory conditions.
In deployed MCF links, temperature variations, bending, and mechanical stress can alter inter-core and polarization coupling, leading to drift in the link transfer function. Consequently, the same input image may produce different received magnitude samples across cores and polarizations, thereby changing the hidden-layer features and potentially degrading classification accuracy when using the original readout weights. In the proposed scheme, only the ELM output-weight matrix $\bm{B}$, defined in Eq.~(\ref{eq:B}), needs to be updated. To compensate for gradual drift in practical deployed fiber links, periodic transmission of labeled probe images can be used to monitor classification accuracy and trigger incremental updates when a sustained performance degradation is detected. Between probe transmissions, high-confidence predictions may serve as provisional labels for decision-directed adaptation, analogous to decision-directed LMS in MIMO equalization. Following an abrupt change in the link conditions, the classification accuracy is first evaluated using the existing matrix $\bm{B}$. If the accuracy falls below the application-specific threshold, $\bm{B}$ can be refitted using ridge regression based on the hidden-layer features extracted from labeled calibration images transmitted through the perturbed link.

As for the communication performance evaluation, Q factors are derived from the recorded BER values.
Q factors against launched optical power (LOP) values are depicted in Fig. \ref{fig:Q_i}(a), for the different MCFs transmission links.
The general trend is that the Q factors increase with the increasing of LOP values, and then saturate near the fiber-nonlinearity-induced threshold.
Error bars of Q factors illustrate the variation of Q factors due to the random characteristics of CC-MCFs transmission channel including MIMO responses and SMD.
Results show that the 50-km MCFs link with a lower SMD value at 8.07 ps/$\sqrt{\mathrm{km}}$ exhibits higher Q factors that indicate a better communication performance.
For the 60-km heterogeneous link constructed by two different types of MCFs, Q factors decrease due to the deteriorated SMD.
Although the transmission distance is relatively short, the communication performance was measured under the bandwidth-limited conditions of the integrated communication-and-computing experiment.
The communication waveform was generated at 20 Gbaud using an AWG with a 20-GHz electrical bandwidth.
This bandwidth limitation introduced a considerable penalty, as indicated by the optical back-to-back Q-factor of approximately 15 dB.
In addition to the bandwidth limitation, the direct LO configuration introduced channel-dependent phase fluctuations after temporal realignment. Although MIMO–CPR was employed to mitigate these fluctuations, residual phase-tracking errors may have contributed to the additional transmission penalty, together with imperfect compensation of other channel impairments.
After propagation through the MCF, additional degradation arose from residual inter-core crosstalk, mode-dependent transmission effects, and imperfect compensation of the transmission impairments by the MIMO equalizer.
Consequently, the measured Q-factor was above 9 dB for the 50-km strongly coupled MCF link.
This result was sufficient for demonstrating QPSK transmission and simultaneous photonic computing, although the communication performance was not optimized as in communication-only transmission experiments.
Figure \ref{fig:Q_i}(b) and (c) illustrate the MIMO equalized SDM tributaries for two cases of MCFs transmission link with LOP fixed at 4 dBm, for a single processed dataset.

\begin{table*}[!t]
	\centering
	\footnotesize
	\caption{Comparisons of photonic computing paradigms in testing accuracy and suitability for submarine edge computing.}
	\label{tab:performance_comparison}
	\begin{threeparttable}
		\begin{tabular}{p{1.5cm} p{1.4cm} p{2.2cm}>{\centering\arraybackslash} p{1.9cm} p{1.4cm} p{3.1cm} >{\centering\arraybackslash} p{2cm}}
			\toprule
			Ref. & Computing Platform & Modulation Rate \& Method & Implementation Method & Algorithm Model & Testing Accuracy & Suitable for Submarine EC \\
			\midrule
			2018 \cite{lin2018all} & D2NN & 11~G AM  & Optical & D2NN & 91.75\% on MNIST & $\times$  \\
			2019 \cite{mengu2019analysis}& D2NN & ~~---~ AM  &O-E hybrid &D2NN & 98.71\% on MNIST & $\times$  \\
			2020 \cite{mengu2020misalignment}& D2NN & ~~---~ AM  &Optical &D2NN & 96.10\% on MNIST & $\times$  \\
			\midrule
			2017 \cite{shen2017deep} & Chip & ~~---~ AM  & O-E hybrid & CONN & 76.7\% on VOWEL & $\checkmark$  \\
			2025 \cite{ou2025hypermultiplexed} & Chip & 10~G IM  & O-E hybrid & DF-CNN & 95.5\% on MNIST & $\checkmark$  \\
			2021 \cite{zhang2021optical} & Chip & ~~---~ AM\&PM & O-E hybrid & C-VONN & 90.5\% on MNIST & $\checkmark$  \\
			2024 \cite{wang2024ultrafast} & Chip & 60~G IM & O-E hybrid & RC & 92.3\% on COVID-19 & $\checkmark$  \\
			2025 \cite{xie2025complex} & Chip &  40~G AM\&PM & O-E hybrid & MVMP & 97\% on MNIST & $\checkmark$  \\
			2025 \cite{chai2025scalable} & Chip & 10~G IM & O-E hybrid & FC-DNN & 93.47\% on MNIST & $\checkmark$  \\
			\midrule
			2023 \cite{fischer2023neuromorphic} & SMF & 250~M PM & Optical & LR & 86.7\% on MNIST & $\checkmark$ \\
			2024 \cite{redding2024fiber} & SMF & 200~M IM & O-E hybrid & ELM & 96.7\% on MNIST & $\checkmark$  \\
			2025 \cite{hitotsumatsu2025photonic} & SMF &20~M PM & O-E hybrid & ELM & 94.93\% on Iris & $\checkmark$ \\
			2025 \cite{kesgin2025fiber} & MMF  & ~~---~ PM & Optical & D2NN & 82.43\% on Fashion MNIST & $\times$  \\
			\midrule
			\textcolor{red}{This work} & \textcolor{red}{MCF} & \textcolor{red}{40 G IQ-M} &\textcolor{red}{ O-E hybrid} & \textcolor{red}{ELM} & \textcolor{red}{94.2\% on MNIST} & $\checkmark$ \\
			\bottomrule
		\end{tabular}
	\end{threeparttable}

	\vspace{2mm}
	\footnotesize{CONN, coherent optical neural network; DF-CNN, dense fully-connected neural network; C-VONN, complex-valued optical neural network; RC, reservoir computing; MVMP, complex-valued matrix-vector multiplication processor; FC-DNN, fully connected deep neural network; LR, linear regression. }
\end{table*}

\section{Open discussions on the potential application in SMART networks}\label{sec2}

Based on the above-stated simulation and experimental results, we believe the proposed photonic computing over CC-MCFs could possibly be applied to SMART networks to perform the edge computing on the distributed sensing information.
Fig. \ref{fig:principle} illustrates the concept of the proposed photonic-edge-computing-assisted SMART network.
SMART network is constructed by multiple submarine communication fiber cables, which are connected by cable branch units (BUs).
Data communication among cable land stations (CLSs) can be realized by the fiber cables, with the assistance of embedded repeaters for the in-line optical amplification use.
From the perspective of reliable communications for SMART configuration, MCF submarine cables could provide higher capacity than traditional single-mode fibers (SMFs) under the physical size limit \cite{sun2023theoretical}.
\begin{figure*}[!t] %
	\centering
	\includegraphics[width=387.00000pt,height=202.95428pt]{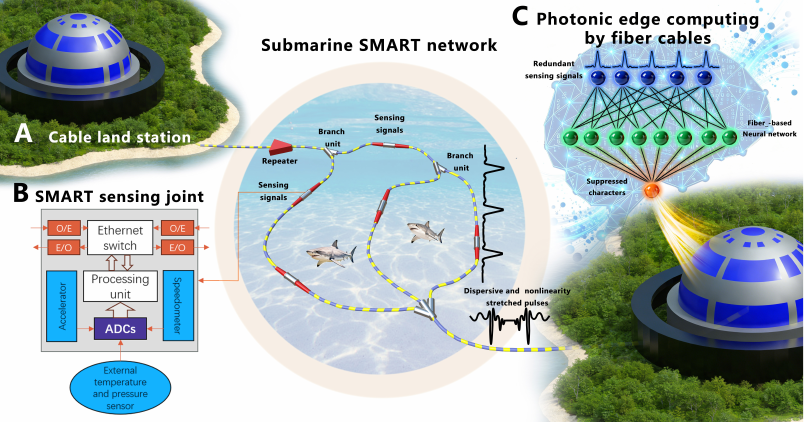}
     \vspace{1em}
	\caption{Concept of the photonic-edge-computing-assisted scientific monitoring and reliable telecommunications (SMART) network.}
	\label{fig:principle}
\end{figure*}
In Fig. \ref{fig:principle}(A), CLSs implement high-speed optical transceivers for communication-signal transmission and reception, as well as sensing signal demodulation for real-time undersea monitoring purpose.
For traditional SMART network, the integration of sensing and communication (ISAC) is realized by transmitting the sensing signals over the same fiber link with communications signals, while occupying an individual wavelength band \cite{lentz2018scientific}.
As for the sensing source, the sensing information is obtained in real time via the accommodated sensing joints within the SMART cables.
Fig. \ref{fig:principle}(B) depicts the inner structure of the SMART sensing joints in the SMART submarine networks.
Different from the distributed fiber sensing (DFS) approach \cite{Roennekleiv2025, SAJian-Ting2024}, the utilization of electronic sensors in the SMART sensing joint exhibits the advantages of high-sensitivity and multiple-parameter sensing, including wave speed, wave acceleration, vibration and temperature changes.
Microprocessing unit and analogue-to-digital converter are also employed in SMART sensing joints to transfer the captured sensing information to analogue mode for optical modulation and transmission.
Moreover, Ethernet switch implemented at the SMART sensing joint is to exchange the sensing information among all sensing joints and CLSs at shores, with assistance of optical transceivers which operate at wavelengths different from those of the communication signals.
In a potential sensing-enabled deployment, a sensing joint may use only the transmitter of a coherent transceiver, while the receiver-side processing can be placed at an edge node or cable landing station to reduce the power consumption of the sensing joint.
The sensing data may be transmitted using a low-complexity modulation format, such as QPSK, depending on the required data rate, receiver sensitivity, and power budget. An Ethernet switch can temporally interleave the suppressed data streams from multiple sensing joints and assign them to predefined sensing time slots on the shared fiber link. Zero padding or guard intervals can be inserted between consecutive sensing packets to facilitate synchronization and avoid transients during slot switching. If these intervals are reserved in advance, the communication signal format is not changed, although the effective communication duty cycle and throughput are slightly reduced. When no sensing data are available, the reserved slots could either remain idle for simple operation or be dynamically reassigned to communication traffic for improved resource utilization.
However, the data redundancy of captured signals from SMART sensing joints is still extremely high, because the underwater environment is stable under most conditions except for the sudden changes in the subsea environment.
Consequently, the redundant signals of sensing joints not only occupy the transmission bandwidth of the submarine fiber cables, but also cause the processing latency for further extracting the useful sensing features at shores.

To address these issues, we could use the proposed integrated photonic computing and communication configuration, to suppress the redundant signal from SMART sensing joints and then directly obtain the extracted features of sensing information, as illustrated in Fig. \ref{fig:principle}(C).
Dispersive and nonlinear characteristics during fiber transmissions could be utilized as the neural hidden-layer expansion and nonlinear kernels for the neural network computing \cite{fischer2023neuromorphic}.
Table \ref{tab:performance_comparison} presents a performance comparison of the proposed photonic computing based on MCFs propagation with other photonic neural computing approaches.
Typical photonic neural computing paradigms include spatial light computing of diffractive deep neural network (D2NN), photonic integrated chip and fiber-propagation-based computing.
The approach of spatial light computing is not very suitable for the edge computing in submarine monitoring cables, due to the large size of space optical path and difficulty in controlling spatial light devices like DMDs, SLMs and CCDs.
However, it indicates that using the optical-electrical hybrid processing method, improvement in classification accuracy could be achieved based on the same dataset of MNIST.
On the other hand, the photonic integrated circuit (PIC) could be accommodated in sensing joints of SMART network, thus supporting the suppression of the redundant sensing data at the edge.
Because a PIC could not directly provide the predicted label, it also requires electrical DSP to assist.
Consequently, the PIC approach to realize submarine edge computing places a further requirement on the power feeding equipment (PFE) to the submarine cables.
In the aspect of classification accuracy, the employment of amplitude and phase joint modulation (AM/PM) and complex-valued neural network structure facilitates the highest classification accuracy of 97\% on MNIST dataset.
As for the fiber propagation based optical computing approach, it is compatible with the edge computing in submarine monitoring system by means of using the fiber transmission link as the computing resources.
The highest classification accuracy is realized by photonic ELM based on SMF propagation achieving 96.7\% accuracy in test, however the modulation rate is limited at several Mbaud.
In this work, we report the MCF-based photonic ELM, which is not only compatible to MCF submarine cable but also shows the improved classification accuracy based on more spatial multiplicity at a high modulation rate of 40 Gbaud, which is highlighted in Table \ref{tab:performance_comparison}.

\section{Conclusion}

In this paper, we reported a novel integration of photonic computing and communications over the specially designed CC-MCFs.
By taking advantage of MCFs-induced spatial multiplicity, enhanced communication capacity and improved computing accuracy could be simultaneously achieved.
Based on our designed and fabricated MCFs with tailored IC-XT and SMD, accurate computing using the MNIST dataset as the benchmark is successfully implemented over the single-wavelength 320-Gbps communication link.
We believe the proposed integration of photonic communication-and-computing architecture could provide an advanced solution to the real-time subsea monitoring based on the SMART configurations, along with the capability of low-latency monitoring.

\section{Appendix}

\subsection{Numerical model of MCFs propagation}

To investigate the performance of photonic ELMs based on MCF propagation, the propagation of optical fields over MCFs could be solved by the split-step Fourier method (SSFM) \cite{sun2023theoretical}.
For every split step $\partial z$, the coupled nonlinear transmission of CC-MCFs could be simplified into the case of distinct interaction between cores $i$ and $k$:

\begin{align}
\frac{\partial E^{x,y}_{i}(z,t)}{\partial z}
&=
\left(
\hat{D}_{i}
+
\hat{NL}_{i}
+
\sum_{k\neq i}\hat{XT}_{ik}
\right)
E^{x,y}_{i}(z,t),
\label{eq:S}
\end{align}
where $E^{x,y}_{i}(z,t)$ represents the optical field in the $i^{\mathrm{th}}$ core with two polarization components. $\hat{D}_{i}$, $\hat{NL}_{i}$, and $\hat{XT}_{ik}$ denote the core-dependent dispersion, nonlinear, and inter-core crosstalk operators, respectively. The subscripts indicate that the corresponding transmission characteristics may vary among different cores or core pairs due to their physical structures and fabrication variations.
The dispersion operator can be described as
\begin{equation}
\hat{D}_{i}
=
\beta_{1,i}\frac{\partial}{\partial t}
-\frac{j\beta_{2,i}}{2}
\frac{\partial^2}{\partial t^2}
+\frac{j\beta_{3,i}}{6}
\frac{\partial^3}{\partial t^3}
-\frac{\alpha_i}{2},
\label{Eq:D}
\end{equation}
where $\alpha_i$ is the attenuation coefficient of the $i^{\mathrm{th}}$ core, and $\beta_{1,i}$, $\beta_{2,i}$, and $\beta_{3,i}$ represent the corresponding group delay, group velocity dispersion (GVD), and dispersion slope, respectively. Different frequency components are linearly mapped into the time domain, resulting in temporal spreading that enriches the feature dimensionality of the signal.
The nonlinearity operator can be given by
\begin{align}
\hat{NL}_{i}
&=
j\gamma_i\frac{8}{9}
\left(
|E^{x,y}_{i}(z,t)|^2
\right),
\end{align}
where $\gamma_i$ represents the nonlinear coefficient of the $i^{\mathrm{th}}$ core. The nonlinear phase evolution in optical fibers provides additional signal transformation and contributes to the diversity of the generated optical features.
The IC-XT operator,
\begin{align}
\hat{XT}_{ik}
&=
-j\kappa_{ik}
\exp
\left(
-j\Delta\beta_{ik}z
\right)
E^{x,y}_{k}(z,t),
\end{align}
where $\kappa_{ik}$ represents the coupling coefficient between the $i^{\mathrm{th}}$ and $k^{\mathrm{th}}$ cores, which is related to the corresponding coupling length $L_c^{ik}$ by $\kappa_{ik}=1/L_c^{ik}$. $\Delta\beta_{ik}$ represents the propagation constant mismatch between the two coupled cores. The phase matching condition (PMC) for mode coupling can be modeled using a Gaussian random process.
IC-XT induces coupling and mixing among different spatial channels, generating a diverse set of signal representations, which significantly enhances the effective feature dimensionality.

\subsection{Design and characterization of MCFs with elevated SMD}

\begin{figure}[!b]
	\centering
	\includegraphics[width=252.00282pt,height=116.82945pt]{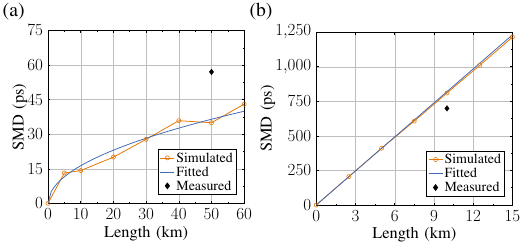}
	\caption{{Simulated and Measured SMD versus fiber length for two types of 4-core fibers.} (a) $\Lambda$ = 19 $\mu$m. (b) $\Lambda$ = 35 $\mu$m.}
	\label{smd-length-ctq}
\end{figure}

\begin{figure} %
	\centering
	\includegraphics[width=252.01077pt,height=133.72766pt]{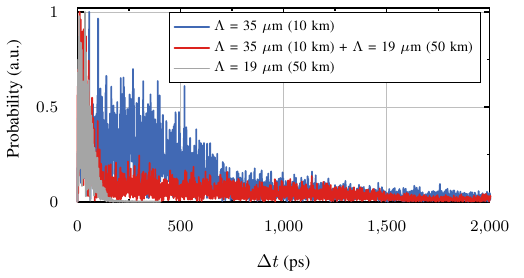}
	\caption{{Measured SMD probability-density distribution of the MCFs links with $\Lambda$ = 19 $\mu$m, $\Lambda$ = 35 $\mu$m and the cascaded 60-km links.}}
	\label{f-s2}
\end{figure}

Fig. \ref{smd-length-ctq} illustrates the simulated and measured SMD for two types of 4-core MCFs.
For the core pitch $\Lambda$ = 19 $\mu$m, SMD exhibits a square-root dependence on fiber length, which is expected at the random coupling regime.
As for core pitch $\Lambda$ = 35 $\mu$m at which the modes exhibit weak coupling, the trend transitions to a linear increase with fiber length.
For the fabricated 50-km MCFs with $\Lambda$ = 19 $\mu$m, the measured SMD value is higher than the theoretical one, which may be induced by insufficient random coupling.
As for the fabricated 10-km MCFs with $\Lambda$ = 35 $\mu$m, the measured SMD values show a good consistency with the theoretical one.
Fig. \ref{f-s2} presents the SMD test results for the end-to-end link, which is constructed by the 10-km 35 $\mu$m core pitch MCFs and the 50-km 19 $\mu$m core pitch MCFs.
Unlike the individual test results of the two fibers, the concatenated fiber’s group delay probability distribution is close to that of the fiber with $\Lambda$ = 19 $\mu$m.

\subsection{Parameter optimization in photonic ELMs}

\begin{figure}[!b]
	\vspace{-0.5em}
      \centering
     \includegraphics[width=252.00031pt,height=123.34988pt]{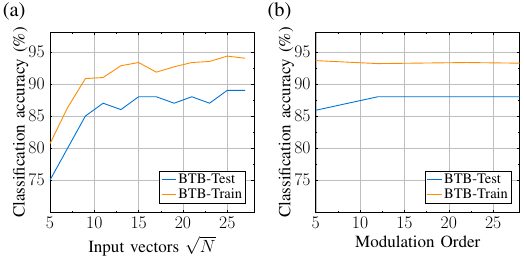}
	\caption{{Parameter optimization of (a) pixel and (b) modulation order.}}
	\label{fig:pixel-modu}
\end{figure}
The number of pixels and brightness granularity in an image affect the classification performance of ELM.
To obtain the optimal settings to pursue a high classification accuracy, we simulated the influence of pixel number and modulation order in optical BTB case, with the results shown in Fig. \ref{fig:pixel-modu}.
Based on results, we determined that a pixel number at 225 and a modulation order of $12$ provide optimal performance.

At the same time, due to the hardware memory-size limitation of the DAC in the experiments, only 700 images (including both the training and test datasets) were sent to DAC, which may result in underfitting of the ELM model.
Therefore, the selection of regularization coefficient $C$ becomes very important.
For LOO cross-validation, the Predicted Residual Sum of Squares (PRESS) statistic can be employed to directly evaluate the LOO error \cite{shao2015effective,myers1990classical}, which can be described as
\begin{equation}
E_{\text{LOO}} = \sum_{i=1}^{N} \left( \frac{y_i - \hat{y}_i}{1 - \mathbf{HAT}_{ii}} \right)^2,
\end{equation}
where $y_i$ and $\hat{y}_i$ denote the true target and the corresponding predicted value of the $i^{\mathrm{th}}$ sample respectively, and $HAT_{ii}$ represents the $i^{\mathrm{th}}$ diagonal element of the $\mathbf {HAT}$ matrix.
The $\mathbf {HAT}$ matrix and the predicted output $\hat{\mathbf{Y}}$ can be expressed as follows:

\begin{equation}
\hat{\mathbf{Y}} = \mathbf{H}\bm{B}
= \mathbf{H} \left( \mathbf{H}^T \mathbf{H} + \frac{\mathbf{I}}{C} \right)^{-1} \mathbf{H}^T \mathbf{Y}
= \mathbf{HAT} \cdot \mathbf{Y}.
\end{equation}

\begin{figure}
	\centering
      \includegraphics[width=251.99393pt,height=129.87747pt]{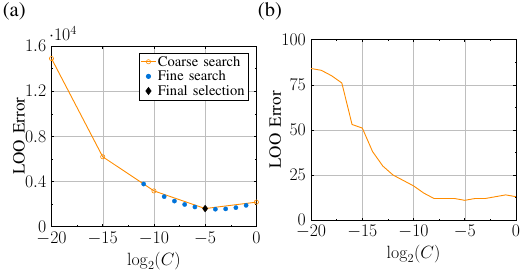}
	\caption{{(a) LOO error vs. (b) testing error with various C on MNIST data.}}
	\label{loo-errror}
\end{figure}

Then, $C$ is determined through a combination of coarse and fine search strategies, with corresponding results illustrated in Fig.~\ref{loo-errror}(a).
As $C$ increases, the LOO error decreases rapidly by means of coarse searching and gradually stabilizes within a certain range.
Meanwhile, the test error exhibits a similar trend with respect to $C$ as depicted in Fig.~\ref{loo-errror}(b), demonstrating a strong consistency with the LOO error.
It indicates that the LOO error can serve as an effective metric for evaluating regularization parameter $C$.

\begin{figure}
	\vspace{-0.5em}
      \centering
     \includegraphics[width=251.99524pt,height=117.35699pt]{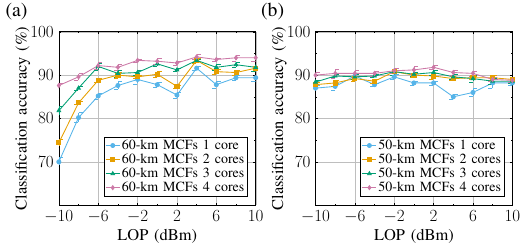}
   \caption{{Classification performance based on different cores of (a) 60-km MCFs and (b) 50-km MCFs}. }
\label{fig:ex_cores}
\end{figure}

At the same time, to investigate the effect of hidden layer expansion on the prediction accuracy, the system performance was evaluated under different numbers of cores, with results given in Fig. \ref{fig:ex_cores}.
Each core supports two polarization-state transmissions.
As a general trend, the classification performance improves as the hidden layer is expanded through the enhanced spatial multiplicity of SDM.
In the case of 50-km MCFs propagation, the slight improvement in classification accuracy could be observed when more cores were received.
However, the 60-km heterogeneous MCF link exhibits a more obvious difference under different core numbers.
In addition, the classification accuracy of 60-km heterogeneous MCFs link outperforms the 50-km MCF link due to the enlarged SMD.

\bibliographystyle{IEEEtran}
\bibliography{jlt}
\end{document}